\documentclass[a4paper,fleqn]{cas-sc}

\usepackage[numbers,sort&compress]{natbib}
\usepackage{amsmath,amssymb}
\usepackage{mathtools}
\usepackage{booktabs}
\usepackage{graphicx}
\usepackage{array}
\usepackage{float}
\usepackage{placeins}

\AtBeginDocument{\hypersetup{
  pdftitle={Numerical accuracy and GPU acceleration in multi-slice strong-strong beam-beam simulations},
  pdfauthor={Derong Xu and Yi-Kai Kan and Demin Zhou and Ji Qiang},
  pdfsubject={Computer Physics Communications submission}}}

\newcommand{\kbb}{k_{\mathrm{bb}}}
\newcommand{\code}[1]{\texttt{#1}}

\begin{document}
\let\WriteBookmarks\relax
\shorttitle{Octopus strong-strong beam-beam framework}
\shortauthors{D. Xu and Y.-K. Kan and D. Zhou and J. Qiang}

\title [mode = title]{Numerical accuracy and GPU acceleration in multi-slice strong–strong beam–beam simulations}
\author[1]{Derong Xu}[orcid=0000-0003-0396-4166]
\cormark[1]
\cortext[1]{Corresponding author}
\ead{dxu@bnl.gov}
\credit{Conceptualization, Methodology, Formal analysis, Writing - original draft, Writing - review \& editing}

\author[1]{Yi-Kai Kan}
\credit{Validation, Writing - review \& editing}
\author[2]{Demin Zhou}
\credit{Validation, Writing - review \& editing}
\author[3]{Ji Qiang}
\credit{Validation, Writing - review \& editing}

\affiliation[1]{organization={Brookhaven National Laboratory},
                city={Upton},
                state={New York},
                postcode={11973},
                country={United States}}
                
\affiliation[2]{organization={High Energy Accelerator Research Organization},
                city={Tsukuba},
                state={Ibaraki},
                postcode={305-0801},
                country={Japan}}
                
\affiliation[3]{organization={Lawrence Berkeley National Laboratory},
                city={Berkeley},
                state={California},
                postcode={94720},
                country={United States}}

\begin{abstract}
Beam-beam interactions are a major factor limiting luminosity in circular colliders. Strong-strong simulations capture the 
self-consistent evolution of both beams, but reliable long-term simulations require control of numerical errors and computational cost. 
We present Octopus, a GPU-accelerated framework for six-dimensional, multi-slice beam-beam tracking. 
Its AI-assisted development combined field-error analysis, independent physics checks, and iterative GPU optimization. 
Four complementary transverse field 
solvers -- soft-Gaussian, particle-in-cell (PIC), Gaussian-subtracted PIC, and spectral -- enable systematic comparisons of field accuracy within a 
common tracking framework. Numerical checks reveal a mesh-induced discontinuity in the beam-beam kick at slice boundaries, which a shared transverse mesh removes.
A wavefront collision schedule executes independent slice interactions concurrently while preserving
each slice’s encounter order. Benchmarks of the production PIC solver agree with analytical
predictions and an estabilished beam-beam simulation code (BeamBeam3D) when Green-function caching disabled.
For an Electron-Ion Collider production workload on one NVIDIA A100 GPU, the wavefront schedule runs
3.6 times faster than sequential slice-pair execution and 3.5 times faster than BeamBeam3D on a 128-core
CPU node. This significant improvement in computational speed makes systematic parameter design studies for next-generation colliders, such as the EIC, far more accessible.
\end{abstract}


\maketitle

\makeatletter
\gdef\@pdfauthor{Derong Xu and Yi-Kai Kan}
\gdef\@pdftitle{Numerical accuracy and GPU acceleration in multi-slice strong-strong beam-beam simulations}
\gdef\@pdfsubject{Computer Physics Communications submission}
\makeatother

%% ===================================================================
\section{Introduction}
\label{sec:intro}

The beam-beam interaction arises from the electromagnetic forces that
colliding relativistic bunches exert on each other. A weak-strong model
freezes one beam as a Gaussian distribution, whereas a strong-strong model
evolves both bunches self-consistently and is needed to capture coherent
two-beam modes and the coupled evolution of both beam distributions.

For highly relativistic beams, the electromagnetic fields are predominantly
transverse. In the quasi-static approximation, the transverse beam-beam force
therefore follows from a two-dimensional Poisson equation. The widely used
particle-in-cell (PIC) method deposits macroparticle charge onto a transverse
mesh, solves for the potential, and interpolates the fields back to the
particles. Integrated Green functions improve the accuracy of this field
calculation for flat beams with large aspect ratios \citep{PhysRevE.62.7287},
and shifted Green functions enable efficient field evaluation between
transversely separated beams \citep{PhysRevSTAB.5.104402}. To account for the
finite bunch length, each bunch is divided into longitudinal slices that
interact successively with those of the opposing bunch. The synchro-beam
mapping of \citet{HirataMoshammerRuggiero1993} treats the coupled transverse
and longitudinal dynamics of these encounters. The longitudinal potential
interpolation described by \citet{OhmiTawadaEtAl2004} and implemented by
\citet{PhysRevSTAB.8.074402} improves convergence with respect to the number
of slices; BeamBeam3D \citep{Qiang2004BeamBeam3D} and a strong-strong
extension of SimTrack \citep{LUO201595} also implement it.

Long-term strong-strong simulations remain computationally demanding because
every turn requires field evaluations and particle updates for many slice
encounters. AthenaGPU implements a multi-slice PIC model for asymmetric
electron-ion collisions and distributes the bunches across GPUs
\citep{PhysRevAccelBeams.26.011001}. WarpX models beam-beam collisions by time
stepping, with transverse Poisson solves on longitudinal grid planes
\citep{MYERS2021102833,WarpXBeamBeamTutorial}, a formulation that differs from
the pairwise slice encounters of synchro-beam tracking. Within synchro-beam
tracking, numerical accuracy and GPU utilization pose two challenges. Field
approximations, mesh discretization, and macroparticle sampling affect the
calculated kicks, and individual slice pairs on small transverse meshes leave
most of a GPU idle. Exploiting concurrency requires identifying independent
encounters while preserving each slice's collision order.

The Electron-Ion Collider (EIC), designed to collide electrons with protons
and ions \citep{osti_1765663}, provides a direct motivation for this work.
Synchrotron radiation damping of the hadron beam is negligible at EIC
energies, making emittance preservation essential for sustained luminosity.
Previous EIC studies have shown that numerical noise in strong-strong PIC
simulations can dominate the calculated hadron emittance growth
\citep{xu:ipac2021-wepab008,luo:ipac2022-wepopt038}. Separating physical
growth from numerical artifacts therefore requires systematic convergence
studies with respect to macroparticle number, transverse mesh resolution, and
longitudinal slicing, together with long tracking
\citep{xu:napac2022-moyd4}. Transient studies, such as the beam-beam response
to electron swap-out injection
\citep{qiang:ipac2021-wepab252,xu:ipac2026-wep1357}, likewise require
efficient strong-strong tracking with controlled numerical uncertainty.

Motivated by these requirements, we develop Octopus, a Julia/CUDA framework
for strong-strong beam-beam tracking, with AI coding agents guided by
theoretical notes and executable checks. Within a common tracking model, we
compare four transverse field solvers, identify and remove a mesh-induced
kick discontinuity at slice boundaries, validate the results against theory
and BeamBeam3D, and execute independent slice encounters concurrently on the
GPU. Section~\ref{sec:physics} defines the physics model.
Section~\ref{sec:methods} describes the development workflow and the
numerical methods, including the field-error and slice-boundary analyses.
Sections~\ref{sec:validation} and~\ref{sec:cuda} present the validation and
the performance, and Section~\ref{sec:summary} summarizes the findings.

%% ===================================================================
\section{Physics model}
\label{sec:physics}

\subsection{Coordinates}
\label{sec:conventions}

Within the ultra-relativistic approximation, we use the canonical
six-dimensional phase-space coordinates
$(x,p_x,y,p_y,z,p_z)$.
The transverse coordinates $x$ and $y$ denote displacements from the
reference trajectory, and the normalized momenta are
\begin{equation}
  p_x=\frac{P_x}{P_0}, \qquad
  p_y=\frac{P_y}{P_0}, \qquad
  p_z=\frac{P-P_0}{P_0},
  \label{eq:normalized_momenta}
\end{equation}
where $P_x$ and $P_y$ are the transverse momentum components,
$P$ is the magnitude of the total momentum, and $P_0$ is the
reference momentum of the corresponding beam.

The longitudinal coordinate is $z=s-l$, where $s$ is the path
length along the design orbit and $l$ is the particle's
path-length coordinate evaluated at the same location.
The ultra-relativistic approximation
gives $z\simeq-c[t(s)-t_0(s)]$, where $c$ is the speed of light in vacuum and $t_0(s)$ is the arrival
time of the reference particle. Thus, $z>0$ corresponds to an
earlier arrival and denotes the bunch head.

Each beam has its own reference momentum and local longitudinal
axis, oriented along its reference direction of motion.
Beam-beam interactions are evaluated in the head-on collision frame, 
where the two longitudinal axes point in opposite directions. 
\citet{Hirata1995} gives the transformation for a finite crossing angle.

\subsection{Transverse field formulation}
\label{sec:transverse}

The beam-beam interaction coefficient is given by
\begin{equation}
  \kbb=q_1q_2\,\frac{Nr_0}{\gamma_0},
  \label{eq:kbb}
\end{equation}
where $q_{1,2}$ are the signed charge numbers in units of the elementary charge, $N$ is the source population, 
and $r_0$ and $\gamma_0$ are the classical radius and Lorentz factor of the kicked species.

In the ultra-relativistic, quasi-static approximation, the transverse potential satisfies
\begin{equation}
  \nabla_\perp^2 U(x,y)=-4\pi\kbb\,\rho(x,y),
  \label{eq:transverse_poisson}
\end{equation}
where the transverse source density is normalized to $\int\rho(x,y)\,\mathrm dx\,\mathrm dy=1$.
The kicks on a particle can be written as
\begin{equation*}
    \Delta p_x= -\frac{\partial U}{\partial x},
  \qquad
  \Delta p_y= -\frac{\partial U}{\partial y}.
\end{equation*}

For open boundary conditions, the potential is
\begin{equation}
  U(x,y)=2\kbb\int
  G(x,y;x',y')\rho(x',y')\,dx'dy',
  \qquad
  G(x,y;x',y')=-\ln\!\sqrt{\left(x-x'\right)^2+\left(y-y'\right)^2}.
  \label{eq:green_convolution}
\end{equation}
At a distance $r$ far from the source centroid,
this gives a far-field kick magnitude $2|\kbb|/r$, with equal contributions
from the electric and magnetic forces of counter-propagating
ultra-relativistic beams.

For homogeneous Dirichlet boundary conditions on the finite box
$\Omega=(0,a)\times(0,b)$, the potential vanishes on the boundary $\partial\Omega$
and can be expressed as a double sine series:
\begin{equation}
  U(x,y)=4\pi\kbb
  \sum_{m=1}^{\infty}\sum_{n=1}^{\infty}
  \frac{\rho_{mn}}
       {(m\pi/a)^2+(n\pi/b)^2}
  \sin\!\left(\frac{m\pi x}{a}\right)
  \sin\!\left(\frac{n\pi y}{b}\right),
  \label{eq:dirichlet_potential}
\end{equation}
where the density coefficients are
\begin{equation}
  \rho_{mn}=\frac{4}{ab}
  \int_0^a\int_0^b
  \rho(x,y)
  \sin\!\left(\frac{m\pi x}{a}\right)
  \sin\!\left(\frac{n\pi y}{b}\right)
  \,\mathrm dy\,\mathrm dx.
  \label{eq:density_sine_coefficients}
\end{equation}

For Gaussian sources in free space, the transverse kick is evaluated analytically
using the Bassetti-Erskine formula \citep{BassettiErskine1980}.
Section~\ref{sec:solvers} describes the field solvers for arbitrary
macroparticle distributions.

\subsection{Longitudinal slicing and synchro-beam mapping}
\label{sec:slicing}

The finite bunch length distributes the beam-beam interaction over a
range of collision positions. To account for this longitudinal
dependence, each bunch is divided into slices, with each source slice
approximated as a thin transverse charge distribution.

Let $z_j^\ast$ denote the representative longitudinal position of
source slice $j$. This position may be chosen as the geometric midpoint
of the slice or as the charge centroid of the slice. The centroid cancels the linear 
term in a slice-averaged Taylor expansion of a smooth longitudinal
response.
A receiving particle at longitudinal position $z$ meets this source
plane at
\begin{equation}
  S(z)=\frac{z-z_j^\ast}{2},
  \label{eq:slice_collision_position}
\end{equation}
measured along its own reference axis. Octopus adopts the synchro-beam
mapping, which consists of a virtual drift to this encounter point, a beam-beam kick,
and an inverse virtual drift, including the associated longitudinal
momentum changes \citep{HirataMoshammerRuggiero1993,XuBB2024}.
The source distribution is transported to $-S(z)$ along its own
reference axis.

Because $S$ depends on the receiving particle's longitudinal position,
the source's transported transverse profile, and hence its potential,
also varies across the receiving slice. Direct numerical evaluation
would require a source-field solution at each particle's encounter
position. To reduce this cost, we use endpoint interpolation
\citep{OhmiTawadaEtAl2004,PhysRevSTAB.8.074402}.
For a receiving slice $[z_{i,L},z_{i,R}]$, the potential is approximated
by
\begin{align}
  &x_\mathrm{CP}=x+S(z)p_x,
  \quad
  y_\mathrm{CP}=y+S(z)p_y,
  \quad
  z_\mathrm{CP}=z,
  \quad
  w=\frac{z-z_{i,L}}{z_{i,R}-z_{i,L}},
  \label{eq:CPauxiliary}
  \\
  &\widetilde U_j\left(x_\mathrm{CP},y_\mathrm{CP},z_\mathrm{CP}\right)
  ={}\left(1-w\right)\,
      U_{j,L}(x_{\mathrm{CP}},y_\mathrm{CP})
     +w\,
      U_{j,R}(x_\mathrm{CP},y_\mathrm{CP}).
  \label{eq:longitudinal_interpolation}
\end{align}

The endpoint potentials $U_{j,L}\left(x_\mathrm{CP},y_\mathrm{CP}\right)$ and $U_{j,R}\left(x_\mathrm{CP},y_\mathrm{CP}\right)$ 
are obtained from the same instantaneous source ensemble transported to $-S(z_{i,L})$ and
$-S(z_{i,R})$, respectively. Both are evaluated at the receiving
particle's actual transverse collision position.

Let $K_{x,\ell}$ and $K_{y,\ell}$, with $\ell\in\{L,R\}$,
denote the transverse kicks obtained by finite differences of
the endpoint potentials and gathered to the particle's transverse
collision-point coordinates:
\[
  \left(K_{x,\ell},K_{y,\ell}\right)
  \approx
  -\nabla_{\perp}U_{j,\ell}
  \left(x_{\mathrm{CP}},y_{\mathrm{CP}}\right).
\]
The transverse kick is obtained by linearly interpolating these
endpoint kicks. The explicit longitudinal kick follows by
differentiating $\widetilde U_j$ with respect to $z_{\mathrm{CP}}$
at fixed transverse collision-point coordinates:
\begin{equation}
\begin{aligned}
  \Delta p_x^{\rm CP}
  &=(1-w)K_{x,L}+wK_{x,R},\\
  \Delta p_y^{\rm CP}
  &=(1-w)K_{y,L}+wK_{y,R},\\
  \Delta p_z^{\rm CP}
  &=-\left.
    \frac{\partial\widetilde U_j}{\partial z_{\mathrm{CP}}}
    \right|_{x_{\mathrm{CP}},y_{\mathrm{CP}}}
   \approx\frac{
      U_{j,L}(x_{\mathrm{CP}},y_{\mathrm{CP}})
      -U_{j,R}(x_{\mathrm{CP}},y_{\mathrm{CP}})
     }{z_{i,R}-z_{i,L}}.
\end{aligned}
\label{eq:interpolated_longitudinal_kick}
\end{equation}

For two colliding bunches, each slice interacts successively with the
slices of the opposing bunch. Taking the reference particles of the
two beams to meet at $t=0$, the nominal encounter time of slices
$i$ and $j$ is
\begin{equation}
  t_{ij}=-\frac{z_{1i}^\ast+z_{2j}^\ast}{2c}.
  \label{eq:slice_collision_time}
\end{equation}
With the head-positive longitudinal convention, the leading slices
collide first. Encounters are ordered by increasing $t_{ij}$.
Both participating ensembles are updated after each encounter,
and subsequent interactions use their updated states.

\subsection{Luminosity evaluation}
\label{sec:luminosity}

Luminosity is determined by the spatial overlap of the colliding
bunches. Let $N_1$ and $N_2$ denote the bunch populations, and
$w_{1i}$ and $w_{2j}$ the population fractions of their respective
slices. In the thin-slice approximation, the luminosity per bunch
crossing is
\begin{equation}
  \ell = N_1N_2 \sum_{i,j} w_{1i}w_{2j}
  \int \rho_{1i}(x,y)\rho_{2j}(x,y)\,
  \mathrm dx\,\mathrm dy,
  \label{eq:luminosity_overlap}
\end{equation}
where each transverse slice density is normalized to unity.
For each encounter, the densities are evaluated from the incoming
slice distributions transported to the collision position.
The luminosity rate is $\mathcal L=f_{\mathrm{coll}}\ell$,
where $f_{\mathrm{coll}}$ is the bunch collision frequency.

For mesh-based evaluation, both slice distributions are deposited
on a shared transverse grid. Their overlap is approximated by
\begin{equation}
  \int \rho_{1i}(x,y)\rho_{2j}(x,y)\,
  \mathrm dx\,\mathrm dy
  \simeq
  \frac{1}{h_xh_y}
  \sum_{\alpha,\beta}
  q^{(1)}_{\alpha\beta}q^{(2)}_{\alpha\beta},
  \label{eq:luminosity_mesh}
\end{equation}
where $h_x$ and $h_y$ are the grid spacings for that encounter,
and $q^{(1,2)}_{\alpha\beta}$ are normalized deposited population
weights, satisfying $\sum_{\alpha,\beta}q^{(1,2)}_{\alpha\beta}=1$.
For the soft-Gaussian model, the overlap is instead estimated by
averaging one slice's Gaussian density over the opposing live
particle ensemble at the particles' encounter positions.

\subsection{Ring transport and radiation}
\label{sec:ring}

Between beam-beam collisions, each beam is transported through
linear six-dimensional one-turn maps or sequences of ring elements.
These maps describe betatron and synchrotron motion, dispersion,
and transverse coupling. Chromaticity adds a momentum-dependent betatron
phase advance, and the associated longitudinal coordinate change preserves
six-dimensional symplecticity \citep{PhysRevE.62.7287}. Crab cavities are
represented by thin symplectic kicks with multiple RF harmonics, including
both transverse and longitudinal momentum changes.

Synchrotron radiation is represented by a localized stochastic
map for radiation damping and quantum excitation, based on
\citet{Qiang2004BeamBeam3D}. The map is applied in coordinates from which
crab dispersion and momentum dispersion are removed and the transverse
betatron motion is decoupled, with the excitation matched to the prescribed
equilibrium covariance. A counter-based random number generator
\citep{Salmon2011} assigns reproducible random samples to each particle and
turn for a fixed seed, independently of the parallel execution order.

%% ===================================================================
\section{AI-assisted development and numerical implementation}
\label{sec:methods}
The physics model of Section~\ref{sec:physics} was implemented through an
AI-assisted development process that combined numerical analysis, physics
verification, and performance optimization. Harness engineering denotes the
design of the working environment of AI agents, including task instructions,
persistent project knowledge, executable tools, and feedback mechanisms. It
supports sustained, iterative work across many coding sessions in industrial
software development \citep{lopopolo2026harness,young2025harnesses}. GPU
performance optimization suits this approach: efficient execution depends on
coordinated choices of data layout, memory management, kernel organization,
and scheduling, and profiling, correctness checks, and runtime measurements
provide concrete feedback on each choice \citep{ouyang2025kernelbench}. In
scientific computing, this feedback must also cover numerical errors and the
reliability of the predicted physical observables. Octopus therefore uses
numerical and physics checks to guide both implementation and performance
optimization.

\subsection{Verification contracts and development workflow}
\label{sec:workflow}

Verification was organized through executable contracts expressing
requirements on the physical model and its implementation. Each contract
evaluated a specified property under defined test conditions, with explicit
acceptance criteria and, where applicable, numerical tolerances; checks that
could not be executed were reported separately from passing checks. Physics
contracts examined consequences of the model assumptions, while
implementation contracts assessed whether the selected methods and settings
were realized consistently by the code.

Physics contracts connected the tracking formulation to structural
identities, limiting regimes, and beam dynamics. Symplecticity checks examined
the single-particle tracking maps, the rigid-source limit tested the
reduction of a strong-strong collision to a weak-strong interaction, and
coherent beam-beam modes tested the response of two self-consistently
evolving beams. Interpreting these requirements within the assumptions of
each model distinguishes the limitations of a physical approximation from
implementation defects. Sections~\ref{sec:eicdemo} and~\ref{sec:yokoya}
present the structural and coherent-mode tests.

Implementation contracts examined consistency across computational
realizations and the effect of configuration choices. CPU-GPU regression
calculations with identical initial conditions compared particle coordinates
and luminosity within specified tolerances (Section~\ref{sec:eicdemo}).
Configuration checks verified that requested options reached the intended
operations and that recorded execution settings reflected the computation
performed. Changes intended solely to improve execution were required to
preserve the checked observables at fixed physical and numerical settings,
and changes to numerical approximations required an assessment of their
accuracy and cost, such as the field-error studies of
Section~\ref{sec:solvers}. Backend agreement complemented the physics checks,
since errors shared by both implementations remain undetected by their
comparison.

The development workflow was directed by human scientific judgment. The
authors defined the physics objectives, reviewed the assumptions,
derivations, and conventions documented in theoretical notes, and retained
responsibility for interpreting discrepancies and selecting methods. AI
assistance through Codex (OpenAI) and Claude Code (Anthropic) supported
numerical analysis, implementation, test construction, and performance
optimization, and candidate changes were evaluated through the applicable
contracts and targeted numerical studies (Section~\ref{sec:gpu_history}).

Structured records of completed work, verified results, open questions, and
reproducible procedures maintained continuity across finite agent context
windows, allowing later sessions to recover the documented state and
reasoning of earlier work. Focused review tasks were assigned to sub-agents,
and selected changes were examined in separate Codex and Claude Code
sessions. Sub-agent reports remained provisional until the coordinating agent
reproduced the claimed behavior and checked its interpretation.

The verification procedures and development guidance evolved with the code.
Investigations identified checks that passed without exercising the intended
behavior, which motivated tests of the operations actually executed and
regression cases shown to fail before a defect was corrected. In one PIC
optimization campaign, adding a read-only diagnostic observer changed the
tracked beam evolution, revealing a tracking-plan cache error and a missing
GPU synchronization; both defects were corrected and the timing baseline was
re-established before further optimization. Such findings, together with
unsuccessful approaches and superseded conclusions, were retained in the
development records maintained with the source code.

\subsection{Complementary transverse field solvers}
\label{sec:solvers}
\label{sec:error}

Solving the transverse Poisson problem is central to strong-strong
simulation: the evolving charge distribution of each slice determines
the field acting on the opposing beam. The accuracy and efficiency of
the field solver therefore determine the reliability and computational cost
of tracking.

Four complementary solvers are implemented in Octopus.
Soft-Gaussian provides an analytic reference for Gaussian sources and
a fast approximation based on evolving beam moments. PIC retains the
distribution structure represented by the macroparticles and serves
as the production model. Gaussian-subtracted PIC investigates whether
analytic treatment of a near-Gaussian source component can reduce
mesh discretization bias. The spectral solver introduces a finite
Dirichlet domain, with gridless and mesh-based formulations that differ
in their preservation of Hamiltonian structure. All four share a
common collision framework that handles slicing, encounter ordering,
longitudinal tracking, and diagnostics.

\paragraph{Soft-Gaussian.}
Each source slice is represented by a Gaussian distribution determined
by its measured centroid and second-order moments. The field is
evaluated using the Bassetti-Erskine
expression~\citep{BassettiErskine1980}. This approximation captures the
evolving slice moments but does not resolve changes in distribution
shape beyond the Gaussian closure.

\paragraph{Particle-in-cell.}
The PIC solver deposits macroparticle charge onto a transverse mesh
using cloud-in-cell (CIC) or triangular-shaped-cloud (TSC) assignment.
A zero-padded Hockney convolution solves the free-space Poisson
problem~\citep{HockneyEastwood1988}. Transverse fields are obtained
by finite differences and gathered to the particles.

\paragraph{Gaussian-subtracted PIC.}
In the EIC tracking study, both beams remain approximately Gaussian.
For a fixed source distribution and mesh, the absolute PIC kick error
scales with the beam-beam interaction strength. Gaussian-subtracted PIC
therefore evaluates the dominant Gaussian field analytically and uses PIC
only for the residual source.

For each directed slice interaction, a Gaussian reference density function $G_{\hat\theta}$
is constructed from the measured slice moments, as in the soft-Gaussian
solver. Its expected deposit is evaluated analytically on the grid and subtracted from
the particle-deposited density function before the numerical mesh solving, after which its analytic field is added
back:
\begin{equation}
\begin{aligned}
  \mathbf K_h^{\rm GS}(\mathbf x)
  &={\cal I}_h{\cal P}_h\!
    \left[{\cal D}_h f_{N_p}
    -\alpha_h{\cal D}_hG_{\hat\theta}\right](\mathbf x)
    +\mathbf K_{\rm BE}(\mathbf x;G_{\hat\theta}),\qquad
  \alpha_h
  &=\frac{\sum_{ij}({\cal D}_h f_{N_p})_{ij}}
          {\sum_{ij}({\cal D}_hG_{\hat\theta})_{ij}} .
\end{aligned}
\label{eq:hybrid}
\end{equation}
Here $f_{N_p}$ is the empirical source density represented by the
$N_p$ macroparticles, and ${\cal D}_h$, ${\cal P}_h$, and ${\cal I}_h$
denote charge deposition, the mesh Poisson solve, and field gathering.
Transverse correlations and other departures from the Gaussian
reference remain in the residual.

The factor $\alpha_h$ makes the deposited residual charge-neutral
on the finite mesh, while the analytic Gaussian add-back remains
unscaled. This introduces a finite-box correction relative to the
nominal full-$f$ decomposition. The correction reduces to
$(1-\alpha_h)\mathbf K_{\rm BE}$ when the discrete operators reproduce
the Gaussian field exactly. 

In this implementation, all macroparticles retain their original equal weights
and represent the full source distribution. This differs from
$\delta f$ beam-beam formulations that evolve particle weights to
represent the residual distribution
\citep{KogaTajima1995,CaiDeltaf2000}.

\paragraph{Spectral.}
The spectral solver represents the potential by the double sine
expansion of Eq.~\eqref{eq:dirichlet_potential} on a rectangular domain
with homogeneous Dirichlet boundary conditions. The finite boundary
and truncation of the expansion introduce distinct approximations
relative to the free-space interaction.

In the gridless formulation, the transverse force is evaluated by
analytic differentiation of the truncated potential, as in the
Hamiltonian spectral approach of
\citet{PhysRevAccelBeams.20.014203}. For a fixed source and domain, the
resulting transverse kick is symplectic: boundary and truncation errors
change the modeled Hamiltonian without breaking the symplecticity of the
kick. Octopus also implements a faster mesh-based formulation, which
interpolates the computed potential and force components separately to the
particles and therefore does not inherit the symplecticity of the gridless
kick. 

\paragraph{Field-accuracy comparison.}
For a known source composed of Gaussian components, the numerical kicks are
compared with the analytical field, obtained from the Bassetti-Erskine
expression for each component, on a uniform probe grid spanning
$\pm4\sigma_x$ and $\pm4\sigma_y$ of the source core. For each source
realization $j$, we normalize the kick error as
\begin{equation}
  E_{\mathrm{med}}^{(j)}
  =
  \frac{
    \operatorname{median}_{i}
    \left\|
      \mathbf K_{\mathrm{solver}}^{(j)}(\mathbf x_i)
      -\mathbf K_{\mathrm{BE}}(\mathbf x_i)
    \right\|_2
  }{
    \max_i\left\|\mathbf K_{\mathrm{BE}}(\mathbf x_i)\right\|_2
  }.
  \label{eq:median_kick_error}
\end{equation}
The median summarizes the typical spatial error without being
dominated by a small number of large deviations. Normalization
by the peak reference kick provides a common scale and avoids
singular relative errors where the reference field vanishes.

\begin{figure}[pos=!htbp]
\centering
\includegraphics[width=0.9\linewidth]{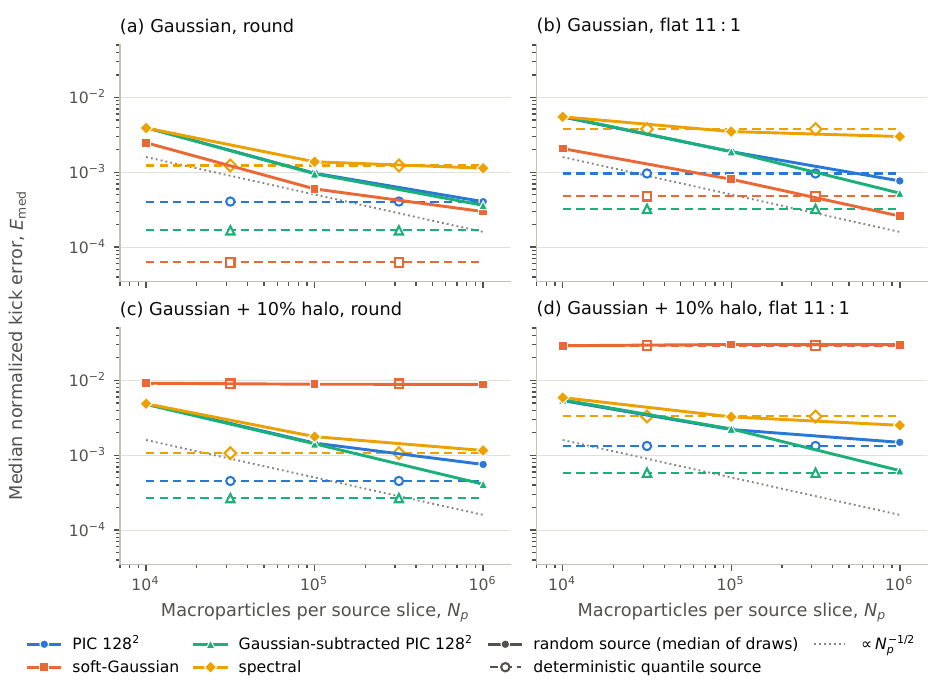}
\caption{Median normalized transverse-kick error,
Eq.~\eqref{eq:median_kick_error}, versus the number of macroparticles for
(a,b) Gaussian sources and (c,d) Gaussian sources with a 10\% halo of twice
the rms size, for round and $11{:}1$ flat beams. Errors are evaluated at
$81^2$ equally weighted probes spanning $\pm4\sigma_x$ and $\pm4\sigma_y$ of
the source core and normalized by the peak analytical kick on the probe grid.
Solid lines are medians over five random source draws (three at $10^6$).
Dashed lines show errors for a fixed deterministic Gausian quantile source of about
$1.6\times10^5$ particles, which avoids random sampling but retains
source-representation and field-solver errors. PIC and Gaussian-subtracted
PIC use $128^2$ cells. The spectral solver uses $127^2$ modes in a square
domain of half-width $16\sigma_x$ for the round source and $127\times383$
modes with half-width $8\sigma_x$ for the flat source, enlarged where needed
to contain all particles.}
\label{fig:noise}
\end{figure}

Figure~\ref{fig:noise} compares the median normalized transverse-kick
errors for round and flat sources of two kinds: a Gaussian, which the
soft-Gaussian model represents exactly, and a Gaussian with a 10\% halo of
twice the rms size, which departs from it. Dashed lines show reference errors
for a deterministic Gausian quantile source, which avoids random sampling
fluctuations while retaining errors from the finite particle representation
and numerical field calculation. PIC and Gaussian-subtracted PIC use the same
number of cells. The spectral solver uses a rectangular domain with Dirichlet boundary conditions, spanning several times the size of the source, and incorporates additional modes along the narrow direction of the flat source; the domain size and mode counts set the balance between
finite-boundary effects and spatial resolution.

For the Gaussian sources [Fig.~\ref{fig:noise}(a,b)], the three mesh solvers
give comparable errors at the smallest macroparticle number, suggesting that
finite-particle sampling dominates. The soft-Gaussian error is smallest and
approximately follows $N^{-1/2}$: its Gaussian assumption matches the
analytical reference, and its error mainly reflects uncertainty in the
measured moments. Gaussian-subtracted PIC additionally retains sampling
fluctuations and discretization errors in the residual field, explaining its
larger errors relative to soft-Gaussian. The spectral errors level off at
large macroparticle numbers, suggesting that numerical field errors become
important as sampling fluctuations decrease. These
include finite-domain effects, spectral truncation, and interpolation errors.
Gaussian-subtracted PIC continues to improve and gives smaller errors than
PIC at the largest macroparticle number in both cases.

The halo separates the model error from the numerical errors
[Fig.~\ref{fig:noise}(c,d)]. The soft-Gaussian error no longer decreases with
the number of macroparticles, because a Gaussian fitted to the measured
moments cannot represent the halo. The mesh-based solvers retain the full
source distribution and continue to converge. Gaussian-subtracted PIC gives
the smallest errors at large macroparticle numbers for both round and flat
sources: its analytic reference carries most of the field, and the mesh
resolves only the residual, which contains the halo and the sampling
fluctuations.

%\FloatBarrier
%\FloatBarrier

Without random sampling fluctuations, the deterministic Gaussian sources
expose the field errors of the solvers themselves. The deterministic source
gives smaller errors than the random sources with the most macroparticles
for soft-Gaussian
and Gaussian-subtracted PIC in the round-beam case. For the
flat source, the deterministic soft-Gaussian error is larger,
whereas the Gaussian-subtracted PIC error remains smaller
than its corresponding random-source result.
For this deterministic flat source, Gaussian-subtracted PIC
also gives a smaller error than soft-Gaussian. Gaussian-subtracted PIC combines
analytic evaluation of the dominant Gaussian contribution,
reducing its mesh discretization error, with a residual
correction that retains information about the full source
distribution.

\begin{figure}[pos=!htbp]
\centering
\includegraphics[width=0.8\linewidth]{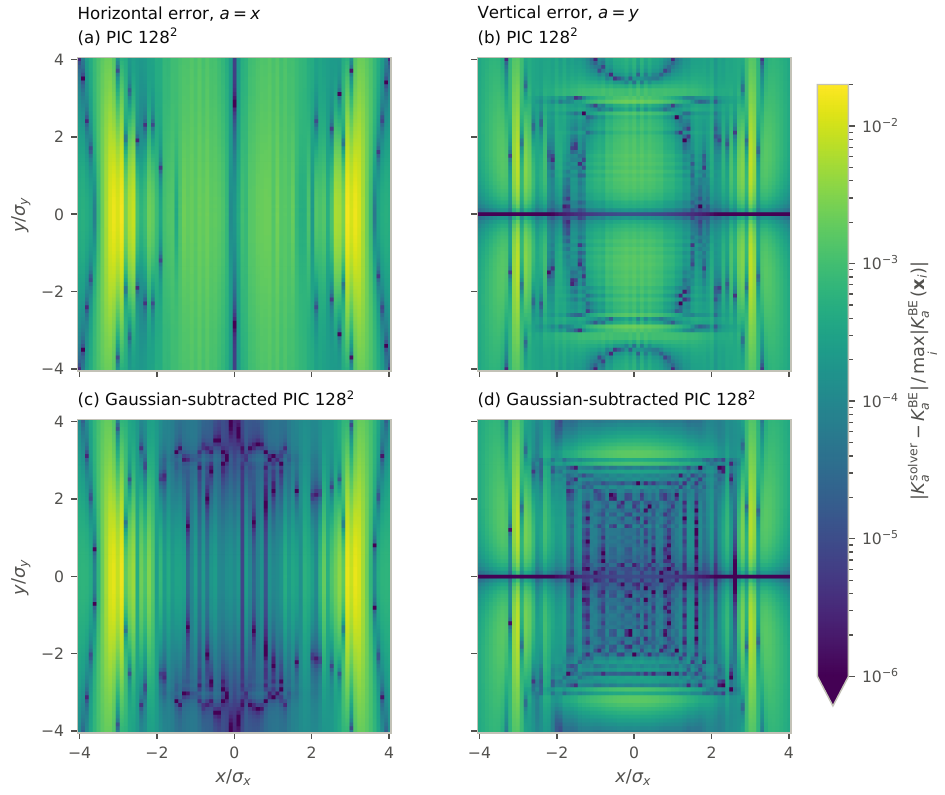}
\caption{Spatial distribution of transverse-kick errors for an
$11{:}1$ flat Gaussian source represented by a deterministic
$400\times400$ Gaussian quantile sample. Panels (a,b) show PIC
and panels (c,d) show Gaussian-subtracted PIC, both with $128^2$ cells and
CIC assignment. The left and right
columns show horizontal and vertical errors, respectively,
evaluated on an $81\times81$ probe grid spanning
$\pm4\sigma_x$ and $\pm4\sigma_y$.
Colors represent
$|K_a^{\mathrm{solver}}-K_a^{\mathrm{BE}}|
 /\max_i|K_a^{\mathrm{BE}}(\mathbf{x}_i)|$,
where $a=x$ or $y$, using a common logarithmic color scale.}
\label{fig:flat_error_maps}
\end{figure}

Figure~\ref{fig:flat_error_maps} further shows the spatial distribution of
horizontal and vertical kick errors for the deterministic flat Gaussian
source. With the same number of cells, Gaussian-subtracted PIC gives smaller
errors than PIC over much of the central region. The largest errors, at
large horizontal offsets, are common to both solvers; they arise from the sparse
outer columns of the quantile source and decrease when the source computational grid is
refined. These maps complement the median errors in Fig.~\ref{fig:noise} by
showing the spatial variation of the errors and the regions where Gaussian
subtraction improves the field approximation.

\subsection{Kick discontinuities across slice boundaries}
\label{sec:boundary}

The slicing scheme of Section~\ref{sec:slicing} represents each source
slice as a thin transverse charge distribution, evaluates its field at the
two endpoints of each receiving slice, interpolates the transverse kick
linearly between them, and obtains the longitudinal kick from the endpoint
potential difference~\citep{OhmiTawadaEtAl2004,KabelCai2004}. These
approximations reduce the computational cost but add source-slicing and
field-interpolation errors to the transverse discretization errors:
collapsing each source slice to one longitudinal position is a zeroth-order
longitudinal deposition, distinct from the transverse CIC or TSC assignment.
The following analysis retains this thin-slice source model and examines
mesh consistency and longitudinal interpolation for PIC; the resulting
consistency requirements also apply to other mesh-based solvers that use
endpoint interpolation.

\begin{figure}[pos=!htbp]
\centering
\includegraphics[width=0.8\linewidth]{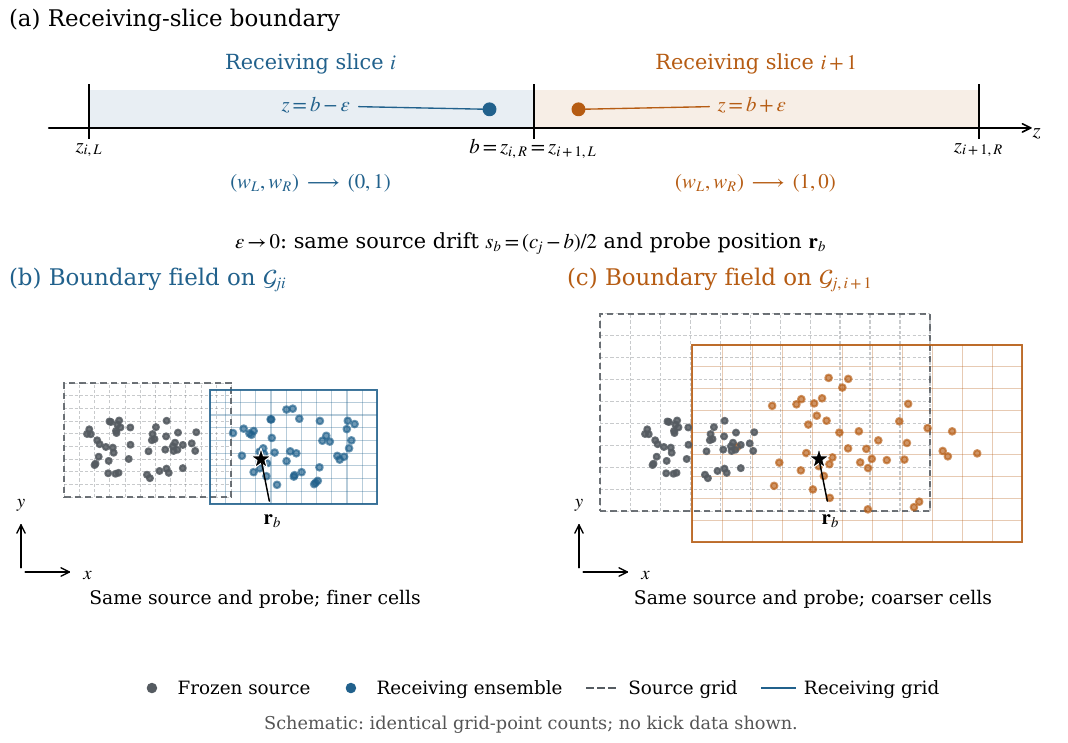}
\caption{Origin of a mesh-induced transverse-kick discontinuity
for a frozen source slice.
(a) A probe approaches the common boundary of receiving slices
$i$ and $i+1$. The interpolation weights select the right endpoint
of slice $i$ and the left endpoint of slice $i+1$, which are the
same longitudinal node.
(b,c) In this limit, the source particles (gray) and transverse
probe position (star) are identical, but the different receiving
ensembles select different adaptive mesh geometries.
Dashed and solid rectangles denote the source and receiving grids,
respectively. The changed
discretization can therefore give different numerical kicks from the same
source.}
\label{fig:mesh_boundary_schematic}
\end{figure}

\paragraph{Transverse kick discontinuities.}
Consider a frozen source slice $j$ and a test particle whose longitudinal
coordinate moves across the boundary
$b=z_{i,R}=z_{i+1,L}$ between two receiving slices
[Fig.~\ref{fig:mesh_boundary_schematic}(a)].
The particle's other coordinates are held fixed. As its position
approaches $b$ from below and above, the endpoint interpolation weights
approach $(0,1)$ and $(1,0)$, respectively, so both limits select the source
field at the same longitudinal node. The exact transverse kick from this
frozen source is therefore continuous across the boundary.

The numerical field also depends on the transverse discretization.
Octopus uses a shifted Green-function convolution
\citep{PhysRevSTAB.5.104402}, with separate source and receiving grids
that have common cell spacings but may have different origins.
For each slice pair, the domains adapt to the transported source at
the two endpoints and to the receiving particles, while the number
of grid points remains fixed. However, crossing a receiving-slice
boundary selects a different slice-pair mesh, even though the source
distribution and probe position have the same boundary limit
[Fig.~\ref{fig:mesh_boundary_schematic}(b,c)].
Different mesh origins and cell spacings change the deposition,
field-solution, and gathering errors, so an arbitrarily small change in the
test particle's longitudinal position can produce a finite numerical kick
difference. Preserving transverse continuity therefore requires adjacent
receiving slices to use the same mesh geometry at their shared boundary.

\paragraph{Longitudinal kick discontinuities.}
Linear interpolation with shared endpoint potentials preserves
longitudinal continuity, but its first derivative is generally
discontinuous. The explicit longitudinal kick in
Eq.~\eqref{eq:interpolated_longitudinal_kick} can therefore
jump when a particle crosses a receiving-slice boundary.

Evaluating the two endpoint potentials on different transverse
meshes can also produce longitudinal kick errors, because their
difference contains mesh-dependent numerical errors alongside
the physical variation of the potential. Using the same transverse
mesh avoids a mismatch caused solely by different mesh geometries.

With one mesh per endpoint, requiring identical meshes both within
receiving slices and across their boundaries forces all receiving slices to
share one mesh for a given source slice, which removes the local adaptation
of the transverse domain.

\paragraph{Mesh strategies and interpolation options.}
Octopus provides three transverse mesh strategies for PIC, selected by
the option \code{interaction\_grid}. The default \emph{slice-pair} strategy
(\code{:slice\_pair}) constructs an adaptive mesh for each directed
slice-pair interaction and uses it for both endpoint solves. The domain
follows the local particle distributions, but adjacent receiving slices can
use different meshes at their shared boundary.

The \emph{source-slice} strategy (\code{:source\_slice}) uses one mesh for a
given source slice and interaction direction across all receiving slices. Its
domain covers the transported source over the full encounter range and the
receiving particles at their collision positions. This provides mesh
consistency within receiving slices and across their boundaries, at the cost
of a broader domain and coarser transverse resolution.

The \emph{node-based} strategy (\code{:node}) retains local adaptation by
assigning a mesh to each shared longitudinal boundary. Each node domain covers
the adjacent receiving slices and the source transports required by the local
solves. When the longitudinal kick is enabled, each directed interaction
evaluates
\[
  U_{j,L}^{\mathcal G_L},\qquad
  U_{j,R}^{\mathcal G_R},\qquad
  U_{j,R}^{\mathcal G_L},
\]
where $\mathcal G_L$ and $\mathcal G_R$ denote the meshes
assigned to the left and right boundary nodes. The transverse kick
interpolates the fields of the first two solves, so adjacent receiving slices
use the same boundary discretization. The longitudinal kick uses the first
and third potentials, both evaluated on $\mathcal G_L$, which makes the
potential difference consistent without imposing one mesh across all
receiving slices. This requires three field solves per directed interaction,
compared with two for the other strategies with linear interpolation; the
additional solve does not increase the interpolation order.

Quadratic longitudinal interpolation is available for the slice-pair and
source-slice strategies. It adds a field solve at the midpoint of each
receiving slice on the same transverse mesh as the two endpoints. Both CIC
and TSC transverse assignment are supported. For all three strategies, fields
are recomputed from the current source at each encounter, so sharing mesh
geometry preserves the self-consistent evolution of the beams.

\begin{figure}[pos=!htbp]
\centering
\includegraphics[width=0.95\linewidth]{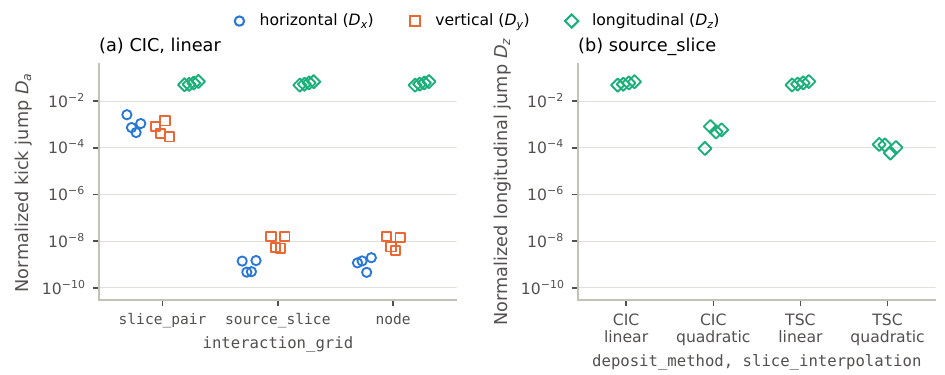}
\caption{Normalized kick jumps across receiving-slice boundaries,
defined by Eq.~\eqref{eq:boundary_jump_measure}.
Both bunches have an $11{:}1$ transverse aspect ratio and use
five equal-width slices with $10^6$ macroparticles per bunch.
All configurations use a $64\times64$ transverse grid.
Four receiving probes start at $x=\sigma_x$, $y=\sigma_y$,
and $p_x=p_y=p_z=0$, with longitudinal positions
$z_b\pm\epsilon$ in two runs,
where $\epsilon/\Delta z=10^{-6}$ and $\Delta z$ is the
slice width. The source beam's distribution is frozen, and the
Green-function cache (Section~\ref{sec:bb3d}) is enabled.
(a) Mesh strategies with CIC assignment and linear interpolation.
(b) Longitudinal jumps for linear and quadratic interpolation with CIC and
TSC assignment using source-slice meshes.
For each method, the four markers of the same color represent
the test particles at four internal slice boundaries, from the smallest $z_b$
on the left to the largest $z_b$ on the right.}
\label{fig:bjump}
\end{figure}

\paragraph{Numerical verification.}
Figure~\ref{fig:bjump} tests boundary continuity using the
PIC solver with the source beam's
distribution frozen. Two runs place test particles at $z_b-\epsilon$ and $z_b+\epsilon$ around each internal
slice boundary. For each momentum component, the normalized
jump is defined as
\begin{equation}
  D_a =
  \frac{|p_a^+-p_a^-|}{|p_a^+|+|p_a^-|},
  \qquad a\in\{x,y,z\},
  \label{eq:boundary_jump_measure}
\end{equation}
where $p_a^\pm$ are the probe momenta at $z_b\pm \epsilon$ after the complete
collision. The longitudinal kick includes the
virtual-drift contributions.

\begin{figure}[pos=!htbp]
\centering
\includegraphics[width=0.95\linewidth]{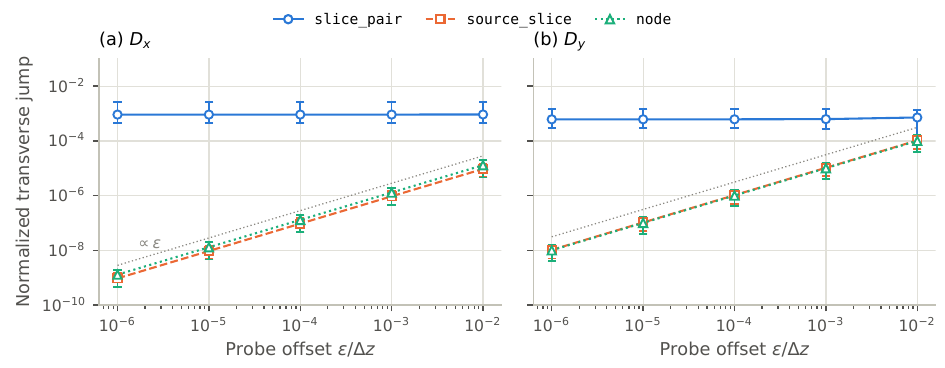}
\caption{Normalized (a) horizontal and (b) vertical kick jumps versus the
probe offset $\epsilon$ from the receiving-slice boundaries for the three mesh
strategies, with CIC assignment and linear interpolation; other conditions as
in Fig.~\ref{fig:bjump}. Markers are medians over the four internal
boundaries and bars span their range; the dotted line is proportional to
$\epsilon$.}
\label{fig:bjump_eps}
\end{figure}

In Fig.~\ref{fig:bjump}(a), the transverse-kick jumps of source-slice and
node-based meshes are several orders of magnitude smaller than those of
slice-pair meshes. Figure~\ref{fig:bjump_eps} identifies the difference as a
discontinuity: with either shared-mesh strategy, the transverse-kick jump decreases
in proportion to $\epsilon$, as expected for a continuous kick, whereas the
slice-pair jump remains finite as $\epsilon\to0$. The similar behavior of the
source-slice and node-based meshes supports shared boundary discretization as
the mechanism responsible for transverse continuity; the node-based meshes
achieve it while remaining adapted to each receiving-slice boundary. Large longitudinal jumps
remain for all three strategies with linear interpolation, indicating that
the linear interpolation error dominates the longitudinal kick jump.

Figure~\ref{fig:bjump}(b) shows that quadratic interpolation
substantially reduces the longitudinal jumps with either
CIC or TSC assignment. The similar results for CIC and TSC
with linear interpolation indicate that changing transverse
assignment alone provides little improvement in this regime.
With quadratic interpolation, TSC gives smaller jumps and 
less variation across the tested boundaries.
The benefit of smoother transverse assignment therefore
becomes more apparent after the longitudinal interpolation
error is reduced.

These measurements assess local kick continuity;
Section~\ref{sec:meshstudy} examines the effect of the transverse
discontinuity on emittance growth in long-term tracking.

\subsection{Discussion}
\label{sec:numerical_discussion}

The preferred configuration depends on the beam distribution, optics,
interaction strength, and observables of interest. Source-slice meshes remove
the mesh switch but enlarge the domain and coarsen the transverse resolution
at a fixed number of cells. Node-based meshes retain local domains at the
cost of an additional field solve for the longitudinal kick. Both strategies
fix the mesh geometry within one collision, so kicks from earlier encounters
can move particles outside the domains used later and add deposition and
gathering errors.

These trade-offs motivate maintaining alternative solvers, mesh strategies,
and interpolation schemes within one framework. AI assistance made their
implementation, integration, and regression testing practical. Shared
tracking conventions and executable contracts enabled controlled
comparisons, while human review guided the physical assumptions and their
interpretation.

Figures~\ref{fig:noise} and~\ref{fig:bjump} characterize static local beam-beam kick errors. Their
accumulated effects depend on correlations with the particle motion: PIC
noise can be temporally correlated~\citep{PhysRevSTAB.18.114201}, and
particles in synchrotron oscillation repeatedly sample the kick
discontinuities, which can affect synchro-betatron resonances important for
EIC-like collisions~\citep{XuCrab2021,rf7b-96z1}. Section~\ref{sec:meshstudy}
assesses these effects in long-term tracking.

Unless otherwise stated, the rest of this paper uses slice-pair meshes,
linear longitudinal interpolation, and CIC assignment.

%% ===================================================================
\section{Validation against theory and BeamBeam3D}
\label{sec:validation}

The verification contracts of Section~\ref{sec:workflow} test whether the
code realizes the specified model consistently; whether the model and its
implementation reproduce beam-beam physics requires comparisons with
independent predictions. This section summarizes the structural and backend
checks and then compares collective observables with analytical theory and
with BeamBeam3D, an independently developed code that implements the same
multi-slice PIC model \citep{Qiang2004BeamBeam3D}. The comparisons progress
from single-slice coherent modes to a multi-slice EIC collision with crab
crossing, and production-size tracking finally assesses the effect of the
slice-boundary discontinuity of Section~\ref{sec:boundary} on emittance
growth.

\subsection{Structural and backend consistency}
\label{sec:eicdemo}

The single-particle maps satisfy their structural identities. For a map with
Jacobian $M$, the symplectic defect $\|M^{\mathsf T}J M-J\|_\infty$,
where $J$ is the symplectic unit matrix, is evaluated with centered finite
differences. For the thin synchro-beam map and the analytic Gaussian kick, the
defect decreases quadratically with the difference step, which identifies it
as finite-difference truncation. The crossing-angle boost and its inverse
compose to the identity at the level of double-precision rounding.

A strong-strong collision with an infinitely rigid source reduces to a
weak-strong collision with the same frozen source. Raising the electron
energy at fixed bunch population makes the electron beam progressively
rigid, and the deviation of the proton coordinates from the frozen-source
result decreases in inverse proportion to the energy for the soft-Gaussian,
PIC, and both spectral formulations. At extreme energies, the deviation
reaches rounding level for the soft-Gaussian and spectral solvers, and the
electron beam remains unchanged.

The CPU and CUDA backends implement the same ordered collision algorithm, so
they are compared directly from identical initial conditions. For short
soft-Gaussian and PIC runs, the contracts require coordinates and
luminosities to agree within a fixed tolerance, and the measured differences
are at rounding level, orders of magnitude below it. The PIC comparison
covers both collision schedules, alternative Green functions and assignment
schemes, and node-based meshes, and it requires identical histories of
Green-function reuse. Single collisions with Gaussian-subtracted PIC and the
spectral solver also agree to rounding error level. The backends differ only in the
order of floating-point reductions, so the comparisons use stated tolerances
rather than bitwise identity.

\subsection{Coherent beam-beam modes}
\label{sec:yokoya}

The coherent dipole spectrum tests the self-consistent dynamics of two
colliding beams \citep{MellerSiemann1981,YokoyaKoiso1990,Alexahin2002}.
The centroid oscillations of two identical beams couple into an in-phase
$\sigma$ mode at the unperturbed tune and an out-of-phase $\pi$ mode shifted
by the beam-beam interaction. We measure this shift through
\begin{equation}
  \Lambda=\frac{Q_\pi-Q_\sigma}{\xi},
  \label{eq:yokoya}
\end{equation}
where $\xi$ is the beam-beam parameter or incoherent beam-beam tune shift in \cite{PhysRevAccelBeams.26.071001}. For
round Gaussian beams, the linearized Vlasov equation gives
$\Lambda\simeq1.21$, because the beam distributions deform in response to the
coherent motion \citep{YokoyaKoiso1990,HerrPieloni2014}.

\begin{figure}[pos=!htbp]
\centering
\includegraphics[width=0.9\linewidth]{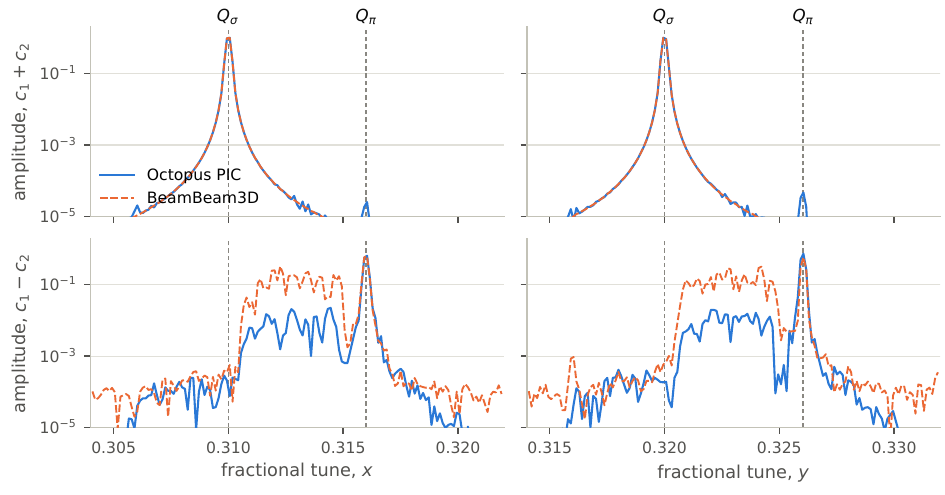}
\caption{Spectra of the sum (top) and difference (bottom) of the two beam
centroids in the horizontal (left) and vertical (right) planes for two
colliding round beams ($10^5$ macroparticles per beam, $128^2$ mesh,
$\xi=0.005$, one slice, 8192 turns). Solid lines: one Octopus PIC run;
dashed lines: one BeamBeam3D run. Each spectrum is normalized to its largest
value. Vertical lines mark the $\sigma$- and $\pi$-mode tunes of the Octopus
run. The BeamBeam3D modes are excited only by sampling noise, which raises
its incoherent continuum relative to the coherent peaks.}
\label{fig:coherent}
\end{figure}

The test collides two identical round beams with one longitudinal slice and
no crossing angle; one beam starts with a small transverse offset
(Table~\ref{tab:yokoya} lists the conditions). The mode tunes are extracted
from Hann-windowed spectra of the sum and difference of the two beam
centroids, with parabolic peak interpolation. The $\pi$ mode is searched
between $Q_0+\xi$ and $Q_0+2\xi$, above the incoherent tune spread of width
$\xi$ that starts at the unperturbed tune $Q_0$. Figure~\ref{fig:coherent}
shows that both modes are clearly separated in each plane.

Table~\ref{tab:yokoya} compares the measured factors with theory. PIC and
Gaussian-subtracted PIC agree with the Vlasov value to about 1\%. Refining the
mesh or reducing the initial offset moves $\Lambda$ toward the theoretical
value by more than the seed scatter, whereas doubling the tracking length
changes it less. Soft-Gaussian gives a markedly smaller factor. Its evolving
moments recover part of the shift above the rigid-bunch value but omit the
feedback of the distribution shape on the coherent motion \citep{Yokoya2000}.
This difference identifies the distribution dynamics that the PIC-based
solvers resolve and the moment closure does not.

BeamBeam3D was run with the same beam and lattice parameters. Its linear map
rotates about the initial beam centroid, so the offset becomes a closed-orbit
shift, and the coherent modes are excited only by sampling noise
(Fig.~\ref{fig:coherent}). Because BeamBeam3D derives its random samples from
the processor layout, three layouts provide different samples. The resulting
factors agree with the Octopus PIC values within their scatter. The two codes
share no source code but implement the same CIC deposition and integrated
Green function; their agreement therefore tests the implementation of a
common method, while the comparison with the Vlasov theory tests the method
itself.

\begin{table}[pos=htbp]
\centering
\caption{Coherent-mode factors $\Lambda=(Q_\pi-Q_\sigma)/\xi$ for two round
beams ($\xi=0.005$, tunes $(0.31,0.32)$, one slice, $10^5$ macroparticles per
beam, initial offset $0.1\sigma$, 8192 turns, $128^2$ mesh for the
mesh-based solvers). Indented rows change one PIC setting at a time. Entries
are means and standard deviations over three random seeds for Octopus and
over three processor layouts for BeamBeam3D.}
\label{tab:yokoya}
\begin{tabular}{lcc}
\toprule
model & $\Lambda_x$ & $\Lambda_y$ \\
\midrule
linearized Vlasov theory \citep{YokoyaKoiso1990} & \multicolumn{2}{c}{1.21} \\
PIC                        & $1.1973\pm0.0035$ & $1.2061\pm0.0004$ \\
\quad $256^2$ mesh         & $1.2018\pm0.0023$ & $1.2091\pm0.0007$ \\
\quad offset $0.025\sigma$ & $1.2043\pm0.0019$ & $1.2121\pm0.0018$ \\
\quad 16384 turns          & $1.1970\pm0.0017$ & $1.2030\pm0.0007$ \\
Gaussian-subtracted PIC    & $1.2021\pm0.0021$ & $1.2092\pm0.0007$ \\
soft-Gaussian              & $1.0957\pm0.0007$ & $1.1002\pm0.0009$ \\
BeamBeam3D                 & $1.1973\pm0.0054$ & $1.2041\pm0.0073$ \\
\bottomrule
\end{tabular}
\end{table}

\subsection{Luminosity with crossing angle and crab cavities}
\label{sec:lumanchor}

A crossing angle reduces the geometric overlap of the colliding bunches. For
Gaussian bunches without hourglass effect, the luminosity relative to head-on
collision is $R=(1+\phi^2)^{-1/2}$ with the Piwinski parameter
$\phi=(\sigma_z/\sigma_x)\tan(\theta_c/2)$ \citep{HerrMuratori2006}. This
test checks the combined boost, slicing, and luminosity evaluation of
Sections~\ref{sec:conventions} and~\ref{sec:luminosity}. Two identical round
Gaussian bunches with negligible hourglass effect collide at a crossing angle
that gives $\phi=2.5$; their charge is small enough that the beam-beam kicks
are negligible. Over five random seeds, the computed luminosity reduction
agrees with the analytical reduction factor $R$ to 0.2\%, and ideal crab cavities restore the head-on
luminosity within the seed scatter.

\subsection{EIC crab-crossing collision compared with BeamBeam3D}
\label{sec:bb3d}

\begin{figure}[pos=!htbp]
\centering
\includegraphics[width=\linewidth]{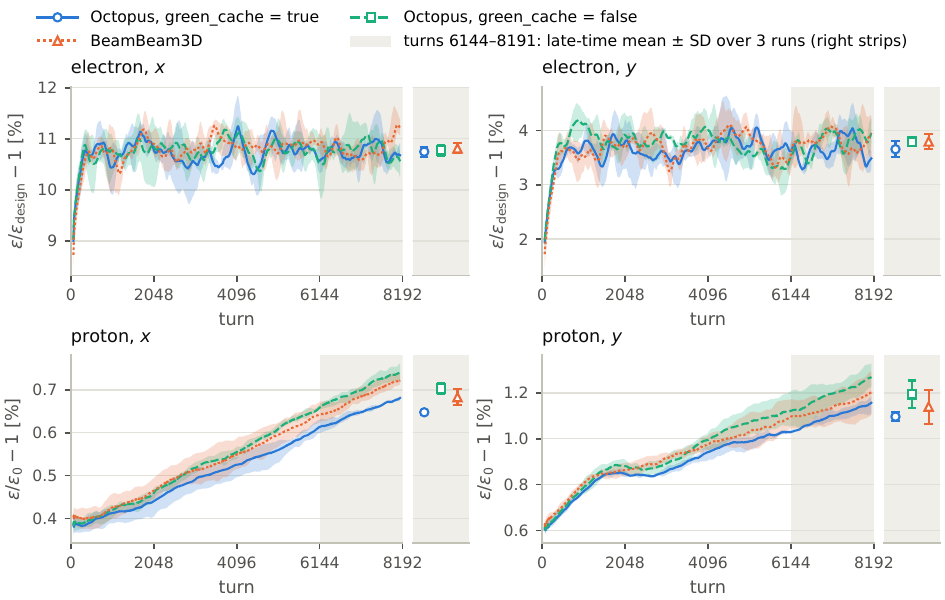}
\caption{Emittance evolution in the EIC crab-crossing collision
(Table~\ref{tab:eic_params}; $10^5$ macroparticles per beam, 15 slices,
$128^2$ mesh, electron damping times of 400, 400, and 200 turns). Electron
emittances are relative to the design values and proton emittances to their
initial values. Octopus is shown with the Green-function cache enabled
(default) and disabled. Curves are 128-turn running means of the three runs;
bands span the three runs. The markers at the right give the late-time means
over turns 6144--8191 (shaded) and their standard deviations over the three
runs.}
\label{fig:eic_compare}
\end{figure}

The preceding tests isolate single components. A multi-turn EIC collision
exercises all of them together: crab crossing, multi-slice synchro-beam
mapping, electron radiation, and the self-consistent evolution of two beams
with very different beam-beam parameters. The comparison uses beam parameters
adapted from the EIC design \citep{osti_1765663} (Table~\ref{tab:eic_params}),
untruncated Gaussian initial distributions, and no chromaticity. Both codes
use the same macroparticle number, equal-population slicing, mesh, CIC
deposition, integrated Green function, linear longitudinal interpolation, and
longitudinal kick (Fig.~\ref{fig:eic_compare}). The electron damping times
are shortened tenfold so that the electron beam reaches equilibrium within
the run; the protons are undamped. Each code is run three times with
different random samples; for BeamBeam3D, these are three processor layouts.

\begin{table}[pos=htbp]
\centering
\caption{EIC beam parameters used in Section~\ref{sec:validation} and
Section~\ref{sec:cuda}.}
\label{tab:eic_params}
\begin{tabular}{lcc}
\toprule
parameter & electron & proton \\
\midrule
energy [GeV]                          & 10 & 275 \\
bunch population [$10^{11}$]          & 1.7203 & 0.6881 \\
$\beta^*_{x,y}$ [m]                   & 0.55, 0.056 & 0.80, 0.072 \\
rms size at the IP $\sigma^*_{x,y}$ [$\mu$m] & 106, 9.5 & 95, 8.5 \\
rms bunch length [mm]                 & 7 & 60 \\
rms momentum spread [$10^{-4}$]       & 5.5 & 6.6 \\
beam-beam parameter $\xi_{x,y}$       & 0.088, 0.100 & 0.0094, 0.0094 \\
betatron tunes $Q_{x,y}$              & 0.08, 0.14 & 0.228, 0.210 \\
synchrotron tune $Q_s$                & $-0.069$ & $-0.01$ \\
crab-cavity frequency [MHz]           & 394 & 197, 394 \\
\midrule
full crossing angle [mrad]            & \multicolumn{2}{c}{25} \\
\bottomrule
\end{tabular}
\end{table}

The two codes differ in a few implementation details that the comparison
retains. Electron quantum excitation is Gaussian in Octopus and uniformly
distributed with the same variance in BeamBeam3D. Octopus builds one adaptive
mesh for each directed slice pair, whereas BeamBeam3D builds one mesh for all
slice pairs that collide at the same step, covering their combined extent.
The comparison therefore tests whether the late-time emittances agree within
the scatter of the runs.

Figure~\ref{fig:eic_compare} shows the electron emittances, which grow to an
equilibrium above the design values, and the steadily growing proton
emittances. With the Green-function cache enabled, Octopus reproduces the
BeamBeam3D electron equilibrium and vertical proton growth, but its
horizontal proton growth lies below that of BeamBeam3D beyond the scatter of
the runs. With the cache disabled, all four late-time emittances agree with
BeamBeam3D within the scatter of the runs. Enabling the cache reduces the
accumulated proton emittance increase by about 8\% in both planes.

The Green-function cache, introduced for performance
(Section~\ref{sec:wavefront}), reuses the Green function of a slice pair while
the requested domain fits within the cached one. A new entry is built with a
margin around the request and is rebuilt only when the request no longer fits
or shrinks well below it, so the cached meshes are coarser than the requested
ones and remain fixed over several turns. The undamped proton growth at this
macroparticle number is dominated by numerical noise
\citep{xu:ipac2021-wepab008,luo:ipac2022-wepopt038} and therefore responds to
this change in the discretization, whereas the damped electron equilibrium
does not.

A separate head-on test without radiation identifies the cell size as the
main lever \citep{OctopusSoftware2026}. In that test, the late growth rate of
the vertical electron emittance follows $a+b/N$ in the macroparticle number
$N$. For slice-pair meshes, the cache reduces the numerical term $b$, the
fitted intercepts $a$ agree within their uncertainties, and uncached runs with
matched cell sizes reproduce most of the reduction. Holding the mesh across
turns adds a smaller effect: in a separate crab-crossing test, it raises the
mean luminosity by 0.1\% relative to uncached runs with approximately matched
cell widths. Figure~\ref{fig:eic_compare} uses same number of macroparticles and
shows a reduction of the proton emittance increase in the same direction as
the reduction of $b$.

Consistency checks at fixed numerical settings confirm that the cache is
implemented consistently on both backends; its accumulated effects require
long runs against an uncached or independent reference. The head-on test and
the comparison with BeamBeam3D provide two such references and show the same
direction of change. Software verification and physical validation are thus
complementary: the former confirms that a change is implemented as intended,
and the latter tests whether the intended change preserves the physics.

\subsection{Long-term effect of the slice-boundary discontinuity}
\label{sec:meshstudy}

\begin{figure}[pos=!htbp]
\centering
\includegraphics[width=\linewidth]{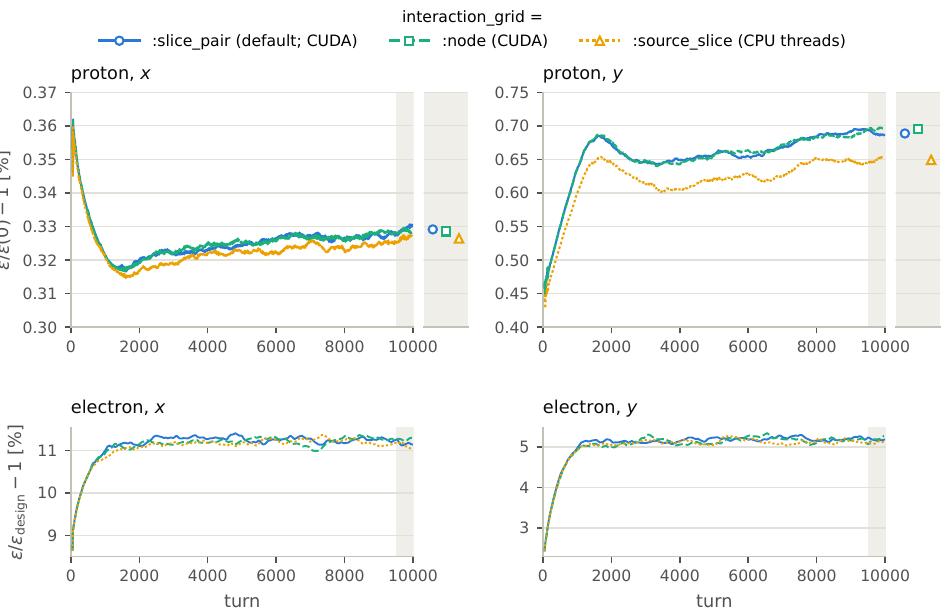}
\caption{Emittance evolution in production-size EIC tracking for the three
mesh strategies (\code{interaction\_grid} = \code{:slice\_pair},
\code{:node}, \code{:source\_slice}); $2.56\times10^6$ electron and
$1.024\times10^6$ proton macroparticles, 15 slices, $128^2$ mesh, electron
damping times of 800, 800, and 400 turns, 15 normal-quantile slices,
Gaussian beams truncated at $5\sigma$, chromaticities of 1 (electron) and 2
(proton), one seed. Top: proton emittance
relative to its value after the first collision; bottom: electron emittance
relative to the design value. Curves are 100-turn running means; the markers
at the right give the means over turns 9500--10019 (shaded).}
\label{fig:mesh_study}
\end{figure}

Section~\ref{sec:boundary} showed that slice-pair meshes produce a finite
transverse-kick jump at receiving-slice boundaries, which shared meshes
remove. To assess its effect on emittance growth, we tracked the EIC
collision at production size with each of the three strategies, using the
production slicing, beam truncation, and chromaticity, shortened electron
damping times, and one random seed (Fig.~\ref{fig:mesh_study}).

Figure~\ref{fig:mesh_study} shows that slice-pair and node-based meshes give
nearly identical proton emittance growth and electron equilibria. The
node-based strategy removes the discontinuity while retaining locally adapted
meshes; their agreement therefore indicates that the discontinuity is not a
significant source of emittance growth in this case. The source-slice
strategy gives lower vertical proton growth. Its shared mesh must cover the
source over the full encounter range, which for these beams makes its
vertical cells substantially larger than those of slice-pair meshes. Because
the node-based meshes remove the same discontinuity without changing the
growth, the lower growth most likely reflects this coarser discretization,
consistent with the effect of the cell size in Section~\ref{sec:bb3d}.

\FloatBarrier

%% ===================================================================
\section{Performance}
\label{sec:cuda}

\subsection{Wavefront collision schedule}
\label{sec:wavefront}

The multi-slice collision is sequential for each slice: every encounter
updates both participating slices, so a slice's later encounters depend on
its earlier ones. Processed one pair at a time, the collision exposes little
parallelism to a GPU, because the deposition, field solution, and gathering
for a single slice pair leave most of the device idle.

\begin{figure}[pos=!htbp]
\centering
\includegraphics[width=0.55\linewidth]{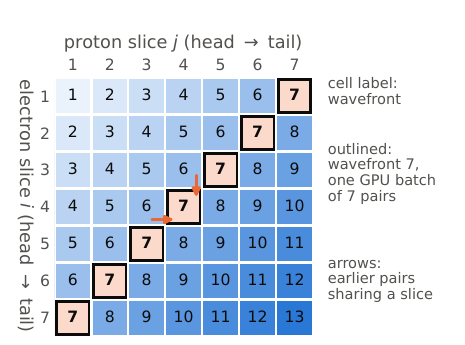}
\caption{Wavefront schedule for seven slices per beam. Each cell is the
encounter of electron slice $i$ with proton slice $j$, both numbered from head
to tail, and its label is the wavefront in which it is executed. 
Wavefronts are executed in increasing order of their labels.
The outlined
cells form wavefront 7, which is executed as one GPU batch; the orange arrows point
from pairs $(3,4)$ and $(4,3)$ to pair $(4,4)$, which shares a slice $j=4$ or $i=4$
and waits for both to complete.}
\label{fig:wavefront}
\end{figure}

Octopus exploits the concurrency that the collision order permits. The slice
pairs are ordered by their nominal encounter times $t_{ij}$
[Eq.~\eqref{eq:slice_collision_time}]. A pair becomes ready once every earlier
pair that shares either of its slices has completed, and the scheduler groups
the ready pairs that share no slice into one \emph{wavefront}. Pairs within a
wavefront act on disjoint sets of particles, so executing them concurrently
applies the same operations to each slice in the same order as the
sequential schedule. Because the encounter times increase monotonically along
each beam, the wavefronts are the anti-diagonals of the interaction matrix
(Fig.~\ref{fig:wavefront}): $n_1$ and $n_2$ slices give $n_1+n_2-1$
wavefronts of at most $\min(n_1,n_2)$ pairs, independently of the slicing
rule, so the number of sequential steps falls from $n_1n_2$ to $n_1+n_2-1$.
Octopus selects this schedule with \code{batch\_mode = :wavefront}, its
default; the source-slice mesh strategy always runs sequentially, because its
mesh covers all encounters of a source slice.

BeamBeam3D organizes the collision in the same steps and evaluates all slice
pairs of a step on one shared mesh and Green function, and it distributes
particles and field domains across MPI processes
\citep{Qiang2004BeamBeam3D}. Octopus instead retains an adaptive mesh for
every slice pair and executes the pairs of a wavefront concurrently on one
device.

The wavefront organizes the CUDA pipeline. Kernels access particles through
slice index lists without temporary copies. The source and field planes of
all pairs in a wavefront are solved in one batched FFT, and persistent
workspaces avoid allocation for each pair. The reductions that determine the
mesh domains, the deposition of both longitudinal planes, the spectral
multiplication, the finite differences, and the gathering all remain on the
device.

The adaptive meshes make the Green function a recurring cost. Each slice pair
uses a shifted integrated Green function
\citep{PhysRevSTAB.5.104402,QiangIGF2006} on its own domain with a fixed
number of cells. Near the hourglass regime, where $\beta^*$ is comparable to
the bunch length, head and tail slices are transversely wider than those at
the waist; a single mesh sized for the widest slices would leave the core
slices coarsely resolved. Adaptive domains keep the cells matched to each
interaction, but the Green function then changes with the domain and would
be rebuilt for every directed pair on every turn. The Green-function cache
(\code{green\_cache}) avoids most of these rebuilds by storing the
transformed Green function of each directed pair and reusing it while the
requested domain still fits. Its margin (\code{green\_cache\_growth}) and
rebuild threshold (\code{green\_cache\_min\_ratio}) trade reuse against a
held, enlarged mesh, whose effect on the numerical emittance growth is
discussed in Section~\ref{sec:bb3d}. With zero margin, the cache reuses only
identical meshes and reproduces the uncached result.

\subsection{AI-assisted optimization of the CUDA pipeline}
\label{sec:gpu_history}

\begin{figure}[pos=!htbp]
\centering
\includegraphics[width=\linewidth]{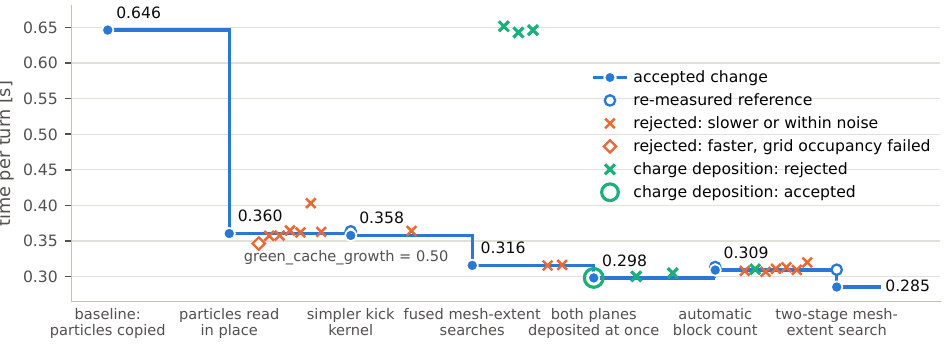}
\caption{Time per turn during the AI-assisted optimization of the CUDA PIC
collision (NVIDIA RTX~4500 Ada; $2.56\times10^6$ electron and $10^6$ proton
macroparticles, 15 slices, $128^2$ mesh, double precision). The line follows
the accepted changes in order, labeled below the axis; accepted values are
medians of three runs, and open circles are re-measured references before a
change. Crosses are rejected proposals that were slower or within the
run-to-run variation, and the diamond is a faster proposal rejected for
insufficient mesh occupancy. Green markers identify the charge-deposition
proposals discussed in the text, including the three particle-sorting
variants near 0.65~s.}
\label{fig:gpu_history}
\end{figure}

The CUDA pipeline reached its present form in a four-day optimization
campaign in July 2026, in which AI coding agents worked in a loop of proposal,
measurement, and decision under the workflow of
Section~\ref{sec:workflow}. The agents proposed each change from profiles of
the current code and implemented it. They then ran the CPU-GPU consistency
contract for PIC collisions and timed the production-size collision in
repeated runs on an NVIDIA RTX~4500 Ada GPU. A change was accepted only if it
passed the contract and reduced the time per turn beyond the run-to-run
variation; otherwise it was rejected and reverted.
Figure~\ref{fig:gpu_history} shows the result. The accepted changes reduced
data movement, by reading the particles of each slice in place instead of
copying them for every slice pair; reduced the number of kernel launches, by
fusing the searches for the extreme particle coordinates that set each mesh
extent and by depositing both longitudinal planes in one pass; and tuned how
the kernels are launched. Together they more than halved the time per turn.
Most proposals did not survive measurement: nearly all timed rejections were
slower or within the run-to-run variation, and the only faster one concerned
the Green-function cache discussed below.

The charge deposition illustrates this loop. A profile of the accepted code
attributed a substantial share of the GPU kernel time to deposition, spread
over many small kernel launches: for every slice pair, the charge of each
beam was deposited on the two longitudinal planes in separate launches. The
agents' first proposal sorted the particle indices of each slice pair by mesh
cell to improve the memory locality of the atomic additions. It passed the
consistency contract but doubled the time per turn, because the sort cost
more than an entire unsorted turn; it was reverted, and a repeated timing
confirmed that the previous performance was restored. A second proposal
deposited both longitudinal planes of a beam in one kernel with unchanged
deposition weights. It halved the deposition launches, shortened both the
deposition and the complete turn, and passed the contract, so it was
accepted. Two refinements, a single launch for both beams and all four planes
and a variant with one particle per thread, also passed the contract but were
slower and were reverted. With deposition reduced to a small fraction of the
turn, the profile no longer justified more elaborate designs such as
shared-memory deposition or physical particle sorting.

The Green-function cache shows how a performance option was assessed for its
effect on the physics. A held, enlarged mesh changes the discretization, so
the cache is not pure memoization: even at its default margin, it changes
particle coordinates within a few turns relative to uncached tracking. In the
July campaign, a larger margin ran faster but was rejected because the
enlarged meshes violated the required grid occupancy. We later made the cache
an explicit choice: \code{green\_cache = false} provides the uncached
reference, \code{green\_cache\_growth} and \code{green\_cache\_min\_ratio} set
the margin and the rebuild threshold, and a zero margin restricts reuse to
identical meshes, which reproduces the uncached result exactly. We asked the
agents to measure the cache's effects on speed and on observables. In a
separate test with node-based meshes on the RTX~4500 Ada, holding the meshes
across turns shortened the turn. The tests summarized in
Section~\ref{sec:bb3d} showed that the cache lowers the numerical emittance
growth through its coarser cells and biases the mean luminosity through the
held mesh. A study can therefore adjust the cache to the observable it
targets; a luminosity comparison at the level of this bias, for example,
states the cache setting.

\subsection{Benchmark on NERSC Perlmutter}
\label{sec:benchmark}

\begin{figure}[pos=!htbp]
\centering
\includegraphics[width=\linewidth]{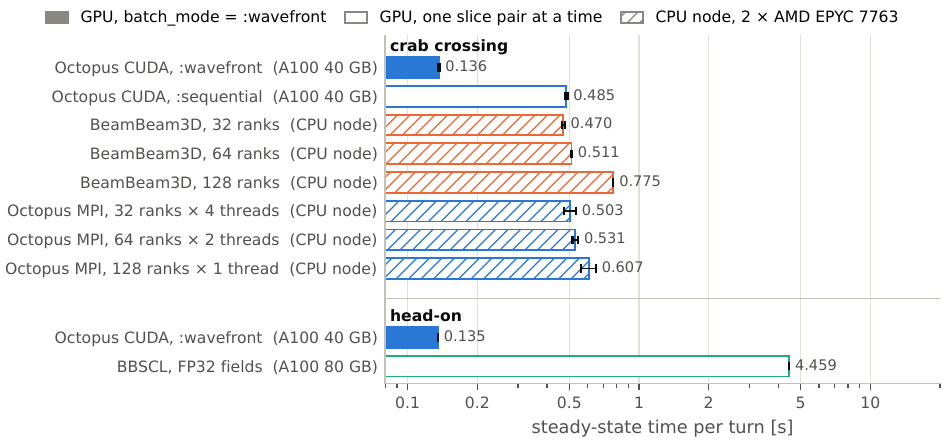}
\caption{Steady-state wall time per turn for the production-size EIC
collision on NERSC Perlmutter ($2.56\times10^6$ electron and
$1.024\times10^6$ proton macroparticles, 15 slices, $128^2$ mesh), for the
crab-crossing (top) and head-on (bottom) workloads. Filled bars: one NVIDIA
A100 GPU with the wavefront schedule; open bars: one A100 executing one slice
pair at a time (BBSCL on an 80~GB A100 with single-precision field
solutions); hatched bars: one CPU node with two AMD EPYC~7763 processors,
labeled by MPI processes and threads. Error bars are standard deviations over
three processes.}
\label{fig:timing}
\end{figure}

The benchmark uses the EIC beams of Table~\ref{tab:eic_params} at production
size, with electron radiation at the design damping times, CIC deposition,
the integrated Green function, linear longitudinal interpolation, no
chromaticity, and double precision; Fig.~\ref{fig:timing} lists the
macroparticle numbers, slices, and mesh. Two workloads are considered: the
crab-crossing collision, which Octopus and BeamBeam3D both model, and the
corresponding head-on collision, which also permits a comparison with BBSCL,
a GPU code developed by K.~Ohmi \citep{OhmiZhang2024, OhmiSCTRBBPIC2022}. All inputs are generated
from one parameter set. The reported quantity is the steady-state wall time
per turn; one-time costs such as compilation, initialization, and warm-up are
excluded, and each configuration is measured in three separate processes on
exclusive nodes.

Octopus runs with its default options, including the Green-function cache.
The wavefront and sequential runs use the same cache settings, so their ratio
isolates the schedule. BeamBeam3D limits its Green-function cost differently,
with one Green function per collision step shared by all slice pairs of that
step. The comparison with BeamBeam3D therefore measures the throughput of the
two codes in the reported configurations.

Figure~\ref{fig:timing} shows that the wavefront schedule accounts for the
GPU advantage. On one NVIDIA A100 GPU, Octopus with the wavefront schedule
runs 3.6 times faster than with the sequential schedule on the same device.
Executed pair by pair, the A100 is only as fast as BeamBeam3D on one CPU node
at its fastest tested layout. With wavefronts, one A100 is 3.5 times faster
than this CPU node. The Octopus MPI backend on the same node performs
similarly to BeamBeam3D. In the head-on collision, Octopus runs 33 times
faster than BBSCL, which evaluates slice pairs one at a time with
single-precision field solutions. % on an A100 with twice the memory.
The scheduler placed BBSCL on an A100 with 80~GB rather than 40~GB of
memory. According to NERSC's documentation, the 80~GB card
has a higher memory bandwidth, so the difference can only have favored BBSCL. 
This ratio reflects the benchmark workload, with few slices and many macroparticles
in each slice, in which most of BBSCL’s time lies in sorting the particles into slices rather than
in its field solver. 
BBSCL was developed to handle collisions with large crossing angles and ultra-low beta functions in modern electron–positron colliders, and it employs a large number of slices (more than 100).
This comparison does not test BBSCL in the regime for which it was designed.

The two schedules agree as closely as repeated runs of one schedule. Repeated
GPU runs with the same seed are reproducible only to rounding level, because
the charge deposition accumulates with atomic additions whose order varies
between runs.

At the measured rate, $10^5$ turns of the production case take a few hours
on one A100, compared with about half a day for BeamBeam3D on one CPU node,
which makes convergence studies over macroparticle number and long tracking
practical on single GPUs.

%% ===================================================================
\section{Summary}
\label{sec:summary}

Octopus combines four transverse field solvers, six-dimensional multi-slice
collision physics, and wavefront-scheduled GPU execution in one strong-strong
framework. Its development with AI coding agents was guided by theoretical
notes and executable contracts, and its results were assessed against
analytical theory and an independent code.

The field-error analysis shows that the accuracy of a strong-strong
simulation depends on the field model as well as on the mesh and the number
of macroparticles. For Gaussian sources, the soft-Gaussian model gives the
smallest field errors, because its model matches the source. With a
non-Gaussian halo, the soft-Gaussian model retains a fixed model error, and
Gaussian-subtracted PIC gives the smallest errors at large macroparticle
numbers. Adaptive slice-pair meshes introduce a kick discontinuity at
receiving-slice boundaries that shared meshes remove; in production-size EIC
tracking, this discontinuity contributes little to emittance growth.

The validation connects these numerical properties to collective
observables. The PIC-based solvers and BeamBeam3D reproduce, to about 1\%,
the coherent beam-beam modes predicted by the linearized Vlasov theory, which
the soft-Gaussian model underestimates, and the luminosity reduction by the
crossing angle agrees with the Piwinski factor. In the EIC crab-crossing
collision, Octopus and BeamBeam3D agree within the scatter of the runs once
the Green-function cache is disabled. The cache lowers the numerical
emittance growth through its coarser cells, an accumulated effect that
consistency checks at fixed numerical settings cannot reveal. Long runs
against uncached or independent references therefore remain necessary when
numerical approximations change.

On one NVIDIA A100 GPU, the wavefront schedule reduces the time per turn of
the production-size EIC collision by a factor of 3.6 and runs 3.5 times
faster than BeamBeam3D on a CPU node. Tracking over $10^5$ turns then takes a
few hours on one GPU. Together, the controlled field errors, the validated
collective dynamics, and this throughput make systematic convergence studies
of the slow hadron emittance growth in the next generation colliders such as EIC practical.

\section*{Code and data availability}

Octopus is released under the MIT license at
\url{https://github.com/xud929/Octopus.jl}~\citep{OctopusSoftware2026}. The
results in this paper were obtained with commit
\href{https://github.com/xud929/Octopus.jl/commit/de1828734e9031255a787679fb2c7f26c579acd5}{\code{de18287}}.
The data that support the findings of this study are available from the
corresponding author upon request.

\section*{Declaration of generative AI and AI-assisted technologies in the manuscript preparation process}

Claude Code (Anthropic) and Codex (OpenAI) assisted with derivations,
implementation, tests, numerical analysis, and editing.  The authors checked
derivations against limiting cases and source conventions, required executable
tests for code changes, recomputed reported values from archived data, and made
all scientific decisions.  The authors take full responsibility for the
software, analysis, and manuscript.

\section*{Declaration of competing interest}

The authors declare no competing financial interests or personal
relationships that could have appeared to influence the work reported in
this paper.

\section*{Export control statement}
  
  The research described herein is Fundamental Research as defined in EAR
  (15~CFR~\S734.8), or Part~810 (10~CFR~\S810.3), as applicable, and as described
  in National Security Decision Directive~189 (NSDD-189), dated September~21, 1985.

\printcredits

\section*{Acknowledgments}
The authors thank K.~Ohmi and H.~Sugimoto for providing
access to BBSCL for the cross-code benchmark.

This work was supported by Brookhaven Science
Associates, LLC under Contract No. DE-SC0012704 with
the U.S. Department of Energy; 
by the U.S. Department of Energy 
Early Career Research Program under Field Work Proposal No. EC-002; 
by the U.S. Department of Energy 
under Contract No. DE-AC02-05CH11231 at Lawrence Berkeley National Laboratory. 
This research used resources of the National Energy Research Scientific Computing
Center (NERSC), a U.S. Department of Energy User
Facility (Project No. m2503).

\bibliographystyle{elsarticle-num-names}
\bibliography{ref}

\end{document}